\documentclass{aa}
\usepackage[varg]{txfonts}
\usepackage{graphicx}
\usepackage{float}
\usepackage{natbib}
\bibpunct{(}{)}{;}{a}{}{,}
\usepackage[colorlinks,linkcolor=blue,urlcolor=blue,citecolor=blue]{hyperref}
\usepackage{caption}
\usepackage{booktabs}
\newcommand{\Lw}{\mathrm{W\,Hz^{-1}}}
\defcitealias{Gozaliasl2026Paper1}{Gozaliasl subm. (A\&A)}

\begin{document}
\nolinenumbers\let\linenumbers\relax
\raggedbottom

\title{Radio activity of brightest cluster galaxies declines with offset from the X-ray
centre}
\titlerunning{Radio activity of brightest cluster galaxies and X-ray offset}

\author{Ghassem Gozaliasl\inst{\ref{Aalto},\ref{Helsinki}}\thanks{e-mail:
ghassem.gozaliasl@aalto.fi}}

\institute{Department of Computer Science, Aalto University, PO Box 15400, 00076, Espoo,
Finland \label{Aalto}
\and Department of Physics, University of Helsinki, Gustaf H\"{a}llstr\"{o}m katu 2, 00560
Helsinki, Finland \label{Helsinki}}

\date{Received --; accepted --}

\abstract{Jets from the central galaxy are thought to keep the gas in many cluster cores
from cooling. If the cooling gas also feeds these jets, central galaxies should be
radio-loud less often when they are displaced from the densest gas. We test this with the
offset between the brightest cluster galaxy and the X-ray centre in eRASS1 clusters of the
Multiband Cluster Atlas. We measure the radio-loud fraction in 1208 clusters with
LoTSS-DR3 data at 144\,MHz, and confirm the result in 4304 other clusters with RACS-mid
data at 1.37\,GHz. The fraction falls smoothly with offset. Between the quartiles with the
smallest and the largest offsets it drops from 34 to 7\,per\,cent in
LoTSS and from 27 to 10\,per\,cent in RACS-mid. The trend is significant
at 9.4 and 10.3\,$\sigma$, with logistic coefficients of $-$0.75$\pm$0.08 and
$-$0.46$\pm$0.05 per standard deviation of log offset. It remains when we account for cluster
mass, redshift and galaxy luminosity, and when we change the definition of radio-loud, the
choice of the central galaxy or the X-ray centre. The radio source does not produce it by
shifting the measured X-ray centre, and we see no evolution out to $z=0.67$. Line
emission from the central galaxy, a sign of cooling gas, also becomes rarer with offset
(4.3\,$\sigma$). Radio-loud sources elsewhere in the cluster become more common
(5.4 and 8.7\,$\sigma$), so these clusters lack radio-loud galaxies only
at their centres. This is what we expect if the dense gas of the core feeds the central
black hole, although the data cannot show that the displacement is the cause.}
\maketitle

\section{Introduction}\label{sec:intro}
The gas in the cores of many clusters should cool within a Gyr, but X-ray spectra show far
less cool gas than we would then expect, and the central galaxy is often radio-loud, which means that it hosts a powerful radio
source \citep{Fabian1994,PetersonFabian2006,McNamaraNulsen2007}. Jets from its black hole inflate
cavities and heat the gas, which keeps the core close to thermal balance. Since the jets
are fed by cooling gas, we expect radio-loud central galaxies where a dense, cool core
sits on the galaxy, and fewer of them where the core has been disrupted or displaced.
Observations support this. Radio-loud fractions are higher in clusters with short central
cooling times and low central entropy
\citep{Best2005,Mittal2009,Cavagnolo2009,Hogan2015}, and optical emission-line nebulae,
which trace cold gas, are mostly found in the same cores \citep{Cavagnolo2009,Hamer2016}.

\begin{figure*}[t]
\centering
\includegraphics[width=\textwidth]{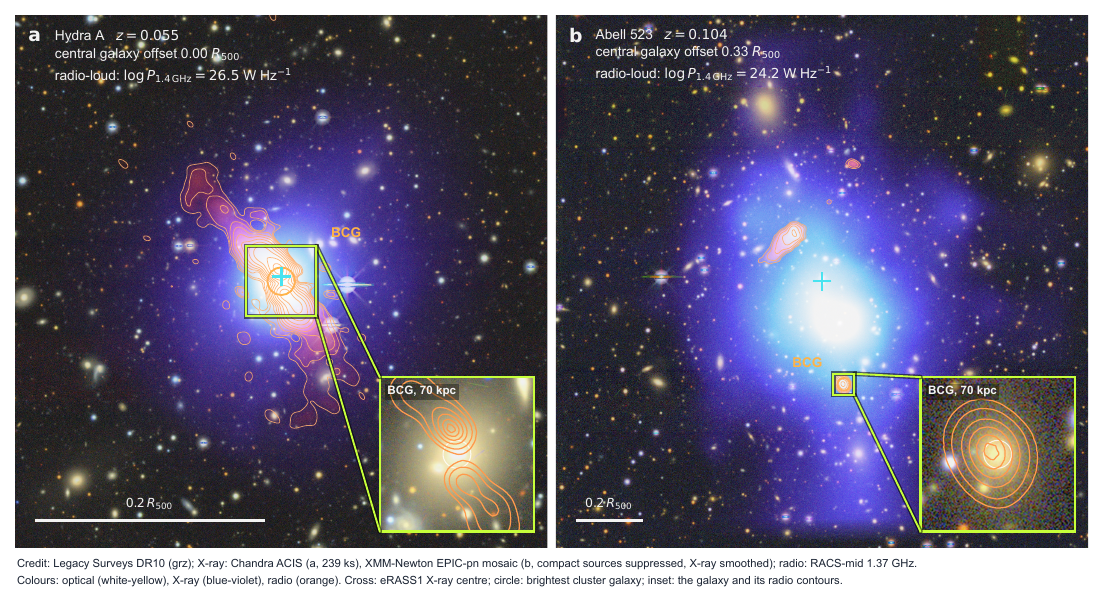}
\caption{\textbf{Radio-loud central galaxies on and off the X-ray centre.} Legacy Surveys
DR10 optical image (white and yellow) with smoothed X-ray emission (blue and violet) and
RACS-mid 1.37\,GHz emission (orange; contours at 4$\sigma$ and doubling levels). The cross
marks the eRASS1 X-ray centre and the circle the BCG; their separation is the offset of
this paper. \textbf{a}, The common case: Hydra A ($z=0.055$; Chandra, 239\,ks), with the
BCG on the X-ray centre (offset $0.004\,R_{500}$, with $R_{500}$ defined in
Sect.~\ref{sec:erass1}) and jets and lobes that inflate cavities
in the gas. \textbf{b}, The rarer case: Abell 523 ($z=0.104$; XMM-Newton EPIC-pn mosaic
with compact sources suppressed), an irregular, merging cluster whose radio-loud BCG lies
$0.33\,R_{500}$ from the eRASS1 centre and $0.18\,R_{500}$ from the peak of the extended
emission. The insets show the BCGs, 70\,kpc across, with RACS-mid contours; the lime boxes
mark their position. The elongated source to the north-east in \textbf{b} is 520\,kpc from
the BCG, its axis is $66^\circ$ from the direction to it and its brightest peaks have only
faint optical counterparts, so we do not associate the two.}
\label{fig:cover}
\end{figure*}

Mergers can disrupt a cool core \citep[for the thermodynamic definition
see][]{Hudson2010}, or make the gas slosh so that the X-ray peak moves away from the
central galaxy. This is why the distance between the brightest cluster galaxy (BCG) and
the X-ray peak or centroid (Fig.~\ref{fig:cover}) is used to tell how disturbed a cluster
is, for example to classify mergers \citep{Mann2012} and to compare Planck and X-ray
selected samples \citep{Rossetti2017}. It only needs two positions, so we can measure it
in surveys that are too shallow for concentration, centroid shift or power ratios.

The first eROSITA all-sky survey \citep[eRASS1;][]{Predehl2021,Merloni2024} provides
optically confirmed X-ray clusters over the western Galactic hemisphere, with the
positions of their brightest members \citep{Bulbul2024,Kluge2024}. The LOFAR Two-metre Sky
Survey \citep[LoTSS;][]{Shimwell2022} and the mid band of the Rapid ASKAP Continuum Survey
\citep[RACS-mid;][]{McConnell2020RACS} cover large parts of the same sky. Together they
give us several thousand clusters with both an offset and a radio measurement of the
central galaxy. This is ten times more than in earlier studies, although we know much less
about each cluster. In this sample the radio-loud fraction of central galaxies falls from
34 to 7\,per\,cent between the quartiles with the smallest and the
largest offsets, and we find the same trend in a second survey.

This work is part of the Multiband Cluster Atlas (Sect.~\ref{sec:atlas}). We set the criterion of each test below before running it.
Appendix~\ref{app:ledger} lists all tests, including those that failed. We chose to study
the offset after we had worked with X-ray morphology ranks of the same clusters, and Appendix~\ref{app:ranks} compares the two.

We present the results in Sect.~\ref{sec:results} and discuss them in
Sect.~\ref{sec:disc}. We use the
\citet{Planck2020} flat $\Lambda$CDM cosmology
($H_0=67.7$\,km\,s$^{-1}$\,Mpc$^{-1}$, $\Omega_{\rm m}=0.31$) and
$S_\nu\propto\nu^{-\alpha}$ with $\alpha=0.8$.

\section{Data}\label{sec:data}
\subsection{The Multiband Cluster Atlas and the cluster ranks}\label{sec:atlas}
The Multiband Cluster Atlas\footnote{\url{https://gozaliasl.github.io/cluster-atlas/}}
brings together X-ray, optical and radio data of the clusters in the primary eRASS1
catalogue \citep{Bulbul2024}. We use the 10\,427 clusters that have enough exposure and
photons for \citetalias{Gozaliasl2026Paper1} to rank them, once as mergers and once as cool
cores.

Most eRASS1 clusters have only tens of X-ray photons, too few to see directly whether a
cluster is merging or has a cool core. \citetalias{Gozaliasl2026Paper1} therefore trained
neural networks on simulated clusters, made to look like eRASS1 observations with the same
number of photons. The networks give each real cluster a merger score and a cool-core
score. The clusters are then ordered by each score among clusters with similar photon
counts. The result is a merger rank and a core rank between 0 and 1, where 1 is the most
merger-like or the most cool-core-like cluster. The ranks describe how the X-ray image
looks compared with other clusters. They are not probabilities. In deep Chandra images of
267 clusters, the core rank follows the X-ray concentration closely (Spearman coefficient
0.81), and the merger rank follows the centroid shift, a measure of disturbance, less
closely (0.49). Apart from this selection of clusters, our main result does not use the ranks. We need them
only for one of the checks and for the comparison with emission lines.

\subsection{Cluster properties and the offset}\label{sec:erass1}
The optical catalogue of the eRASS1 clusters \citep{Kluge2024} gives a spectroscopic or
photometric redshift, a richness $\lambda$ that measures the number of member galaxies, the optical
centre chosen by the cluster finder, and the
position and magnitude of the BCG. We take the X-ray centre from the cluster fit; the
catalogue also gives the detection position and its error. The BCG is our central galaxy,
and we use the optical centre as an alternative.

We define the offset as the projected distance between the BCG and the X-ray centre in
units of $R_{500}$. This is the radius within which the mean density of the cluster is 500
times the critical density of the Universe at the cluster redshift. We take $R_{500}$, and
the mass $M_{500}$ and X-ray luminosity $L_{500}$ within this radius, from
\citet{Bulbul2024}. The offset is available for 10\,287 clusters. The median is
0.17\,$R_{500}$, and the logarithm of the offset has a standard deviation of
0.64\,dex. The X-ray centre has a median positional error of
0.044\,$R_{500}$. Offsets measured from the fit and from the detection position
agree well, with a Spearman coefficient of 0.94.

\begin{table*}[!t]
\caption{Properties of the three radio samples. Counts are photons within $R_{500}$; the
exposure is that of the cluster in eRASS1.}
\label{tab:sample}
\centering\small
\begin{tabular}{lrrr}
\toprule
 & LoTSS (discovery) & RACS-mid outside (confirmation) & RACS-mid inside LoTSS \\
\midrule
Clusters & 1208 & 4304 & 729 \\
Radio-loud & 248 & 785 & 171 \\
Radio-loud fraction & 0.205 & 0.182 & 0.235 \\
Median redshift & 0.254 & 0.179 & 0.175 \\
Maximum redshift & 0.668 & 0.306 & 0.306 \\
Median richness $\lambda$ & 34.0 & 22.2 & 29.0 \\
Median counts within $R_{500}$ & 32 & 58 & 45 \\
Median exposure (s) & 83 & 170 & 84 \\
Spectroscopic redshifts & 0.81 & 0.33 & 0.86 \\
Median offset ($R_{500}$) & 0.133 & 0.108 & 0.101 \\
Median declination (deg) & 17 & $-$40 & 16 \\
\bottomrule
\end{tabular}
\end{table*}

\subsection{Radio data}\label{sec:radio}
We use LoTSS-DR3 \citep[144\,MHz;][and the public release]{Shimwell2022,SrcLoTSS} and
RACS-mid \citep[1367.5\,MHz;][]{McConnell2020RACS}. For each cluster we take the brightest
catalogue source above 1\,mJy within $6''$ (LoTSS) or $8''$ (RACS-mid, which has a beam of
$11''$) of the BCG. We convert its flux density $S$ at the observing frequency $\nu$ (in
MHz) to a 1.4\,GHz-equivalent power, $P=4\pi D_L^2
S\,(1+z)^{\alpha-1}(1400/\nu)^{-\alpha}$, where $D_L$ is the luminosity distance.
\label{sec:power}We call a central galaxy radio-loud if $P\ge3\times10^{23}\,\Lw$ and
radio-quiet otherwise. In the local Universe, active galactic nuclei (AGN) outnumber
star-forming galaxies among radio sources above about $10^{23}\,\Lw$
\citep{Best2005Sample}. Our threshold is three times higher, so most of our radio-loud
sources should be powered by a black hole. With the 1\,mJy limit
we can see all such sources up to $z=0.668$ in LoTSS and $z=0.306$ in RACS-mid, and we
leave out clusters at higher redshift. To make sure that a cluster is covered, we require
at least 800 (LoTSS) or 100 (RACS-mid) catalogue sources within one degree. Chance matches
are rare: at positions shifted by 0.2 to 0.5 degrees, fewer than 1 per cent of the
clusters would be called radio-loud, even with the larger apertures of
Sect.~\ref{sec:robust}.

We use the LoTSS sample for \emph{discovery}. It has 1208 clusters, of which
248 are radio-loud. The \emph{confirmation} sample contains the RACS-mid clusters
that are not in the LoTSS sample, 4304 clusters with 785 radio-loud. It comes
from a different survey at a different frequency, and mostly from a different part of the
sky. Another 729 clusters (171 radio-loud) have RACS-mid data but are also in
the LoTSS sample. We show them separately, because they are not independent of the
discovery sample. Compared with the confirmation sample, the LoTSS clusters are richer and
at higher redshift, more of them have spectroscopic redshifts, and their X-ray centres
rest on fewer photons (Table~\ref{tab:sample}). If we see an effect in both samples, it is
unlikely to come from one catalogue, one frequency or one type of cluster. The same
differences may also change the strength of the effect.

\subsection{Spectra, mid-infrared photometry and simulations}\label{sec:spectra}
We searched for spectra within $2''$ of the BCG and of the optical centre in Data Release
1 of the Dark Energy Spectroscopic Instrument \citep[DESI;][]{DESIDR1}, with the
FastSpecFit-based line fluxes of NOIRLab Astro Data Lab, and in the Sloan Digital Sky
Survey (SDSS-I/II), with the MPA-JHU line fluxes \citep{Brinchmann2004,Abdurrouf2022}. We
only use a galaxy if its spectroscopic redshift is within 0.01 of the cluster redshift.
This leaves 647 BCGs with DESI and 707 with SDSS spectra. We also matched
the same positions within $3''$ to AllWISE, which gives mid-infrared magnitudes $W1$ and
$W2$ at 3.4 and 4.6\,$\mu$m.

\label{sec:sims}
For the comparison with simulations we use the simulated clusters of
\citetalias{Gozaliasl2026Paper1}. They come
from cosmological hydrodynamical simulations, the FLAMINGO jet, strongest-feedback and fiducial runs and from Simba-C
\citep{Schaye2023,Kugel2023,Dave2019,Hough2024}. For each cluster we have the X-ray
photons around the halo centre, in units of $R_{500}$, and the accretion rate and mass of
the most massive black hole.

\section{Method}\label{sec:methods}
Our analysis has three parts. We first measure how the radio-loud fraction depends on the
offset (Sect.~\ref{sec:stats}) and check the result against other explanations
(Sects.~\ref{sec:checks} and \ref{sec:power2}). We then look at other signs of activity in
the same clusters, namely radio sources outside the centre and emission lines
(Sects.~\ref{sec:satmethod} and \ref{sec:linemethod}), and compare the result with
simulations (Sect.~\ref{sec:simmethod}). Section~\ref{sec:criteria} explains when we call a trend real.

\subsection{Radio-loud fraction and logistic regression}\label{sec:stats}
To show the trend, we sort the clusters by offset, divide them into bins with equal
numbers of clusters, and compute the fraction $f$ of radio-loud central galaxies in each
bin. For a bin of $N$ clusters the error is $\sqrt{f(1-f)/N}$.

The fraction can also depend on other properties that change with the offset. We therefore
measure the trend with a logistic regression. For cluster $i$, the probability $p_i$ that
the central galaxy is radio-loud is
\begin{align}
\ln\frac{p_i}{1-p_i}={}&\beta_0+\beta_\lambda x_{\lambda,i}+\beta_z x_{z,i}+\beta_{\rm exp}x_{{\rm exp},i}\nonumber\\
&+\beta_{\rm cts}x_{{\rm cts},i}+\beta_{\rm off}x_{{\rm off},i}.
\label{eq:logit}
\end{align}
Here $x_\lambda$ is the log richness, $x_z$ the redshift, $x_{\rm exp}$ the log exposure
time, $x_{\rm cts}$ the log counts (the X-ray photons within $R_{500}$) and $x_{\rm off}$
the log offset. Richness stands for cluster mass. Redshift allows for evolution and for
the flux limit. Exposure and counts describe how well the X-ray centre is measured. We scale each quantity to zero mean
and unit variance in the sample we fit. The coefficient $\beta_{\rm off}$ therefore tells
how much the log odds $\ln[p/(1-p)]$ change when the log offset increases by one standard
deviation, at fixed values of the other quantities. A negative value means fewer
radio-loud galaxies at large offset. One standard deviation of the log offset is 0.5 to
0.7\,dex in our samples, and 0.64\,dex in the full catalogue.

\label{sec:fits}We maximise the likelihood with iteratively reweighted least squares, with
a small ridge term of $10^{-6}$ for numerical stability. To estimate the errors, we draw
300 to 500 bootstrap samples of the clusters with replacement (400 for the repeated
variants), fit each of them, and take the standard deviation of the coefficients. The
significance is the coefficient divided by this error. When we compare two coefficients,
we take their covariance from the same bootstrap samples. Our main result comes from a
model without the log counts, as we had defined it in advance. When we include the counts,
the coefficients stay the same within the errors (Table~\ref{tab:model}). The checks below
include them, except those with the concentration, the type of redshift and the count
bins.

\subsection{Checks of the trend}\label{sec:checks}
We check the trend in three ways. First, we add a quantity that could explain it to
Eq.~(\ref{eq:logit}), for example the concentration, the cluster mass or the luminosity of
the BCG, and see whether $\beta_{\rm off}$ changes. Second, we repeat the fit for part of
the sample, or with another definition of the central galaxy, the X-ray centre or
radio-loud. Third, we test whether the trend itself depends on redshift or richness, by
adding the products $x_{\rm off}x_z$ and $x_{\rm off}x_\lambda$. A coefficient of zero for
these terms means that the trend is the same at all redshifts or richnesses.

To compare models we use the Akaike information criterion, ${\rm AIC}=2k-2\ln\mathcal{L}$,
for $k$ parameters and a maximum likelihood $\mathcal{L}$; the model with the lower value
is better. We use it to decide between offsets in kpc and in units of $R_{500}$, and to
search for a threshold. For the threshold we compare a straight line in log offset with a
line that changes its slope at a break. We try 25 positions of the break between the 10th
and 90th percentiles of the offsets, without other quantities in the model. In both cases
we ask for a difference of more than 6 in both samples.

\subsection{Radio power and the position of the X-ray centre}\label{sec:power2}
The radio-loud flag does not use the radio power itself. Many central galaxies have no
detected source, and for these we only know that the power is below the limit set by
1\,mJy at the cluster redshift. We include them with a Tobit regression. We assume that
the log power $y_i$ scatters normally, with a constant width $s$, around a linear function
$\mu_i$ of the same quantities as in Eq.~(\ref{eq:logit}). The likelihood is
\begin{equation}
\ln\mathcal{L}=\sum_{\rm detected}\ln\left[\frac{1}{s}\,\phi\!\left(\frac{y_i-\mu_i}{s}\right)\right]
+\sum_{\rm limits}\ln\Phi\!\left(\frac{y_{{\rm lim},i}-\mu_i}{s}\right),
\label{eq:tobit}
\end{equation}
where $\phi$ and $\Phi$ are the normal density and its cumulative distribution, and $y_{\rm
lim}$ is the log of the limit.

We also use the radio power to test whether AGN shift the X-ray centre
(Sect.~\ref{sec:dose}). For this we fit the log offset with a linear regression on the
quantities of Eq.~(\ref{eq:logit}) and on three indicators for radio-loud galaxies, with
powers of $3\times10^{23}$ to $10^{24}$, $10^{24}$ to $10^{25}$ and above $10^{25}\,\Lw$.
The coefficient of each indicator is the mean difference in log offset between the
galaxies in this bin and radio-quiet galaxies.

\subsection{Radio sources outside the centre}\label{sec:satmethod}
We count radio sources in the annulus between $0.05R_{500}$ (or the match radius, if
larger) and $R_{500}$ around the optical centre. A source counts if its power would be
above $3\times10^{23}\,\Lw$ at the cluster redshift and its flux density above 1\,mJy. Many
of these sources are in the foreground or background. To remove them, we count sources in
the same annulus at four random positions 0.3 to 0.6 degrees away, and subtract the mean.
We then fit the remaining number per cluster with a linear regression on the quantities of
Eq.~(\ref{eq:logit}), where the offset is that of the optical centre. The coefficient is
the change in the number of sources per cluster for one standard deviation of log offset.

\subsection{Emission lines and X-ray morphology}\label{sec:linemethod}
We call a galaxy a line emitter if its H$\alpha$ flux is more than three times its error
and the rest-frame equivalent width is above 3\,\AA\ ($z<0.35$, DESI or SDSS), or if the
[O\,\textsc{ii}] doublet has the same flux significance and an equivalent width above
5\,\AA\ (DESI, to $z=0.6$; Appendix~\ref{app:lines}). Some DESI lines have a fitted
amplitude of exactly zero and no error. We counted these as non-detections, because
leaving them out would keep only emitters. We made this change before running any test on
the lines. The number of emitters is small, so the model for their fraction contains only
richness, redshift and offset. When we also include the core rank, we add the exposure and
the counts.

For the X-ray morphology we use the merger and core ranks of Sect.~\ref{sec:atlas}. When we
relate line emission to a rank alone, we keep the rank on its scale from 0 to 1, with richness and
redshift in the model, so the coefficient compares the top with the bottom of the ranking.
We also quote the area under the curve, the probability that a random emitter has a higher
rank than a random non-emitter (0.5 if the rank carries no information).

\subsection{Simulated clusters}\label{sec:simmethod}
For each simulated halo we draw 100 photons within $R_{500}$, smooth the count map with a
Gaussian of $0.1R_{500}$, and measure the distance between the peak and the halo centre. We
do this five times and average the log offsets. We call the central black hole active if
its accretion rate is among the top 20 per cent of halos of similar mass and redshift (mass
terciles below and above $z=0.25$). As a second definition we use a radio power estimated
from the accretion rate and the black-hole mass with the fundamental plane, with a scatter
of 0.8\,dex. We fit Eq.~(\ref{eq:logit}) to this flag with halo mass, redshift and offset.
The range of offsets differs between the simulations and the data, so we compare the
coefficients per dex of offset.

\subsection{When we call a trend real}\label{sec:criteria}
A trend in one sample can appear by chance, so we ask for two things. First, the trend
must be significant at more than $3\sigma$ in the LoTSS sample. Second, it must appear
again in the RACS-mid sample, which contains other clusters, with the same sign and at
least $2\sigma$ (more than $3\sigma$ for some tests). We chose these limits before we ran
the tests. If we had not set a limit for a test, we call it exploratory.
Appendix~\ref{app:ledger} lists all tests and their results, including those that failed.

\begin{figure*}[!t]
\centering
\includegraphics[width=\textwidth]{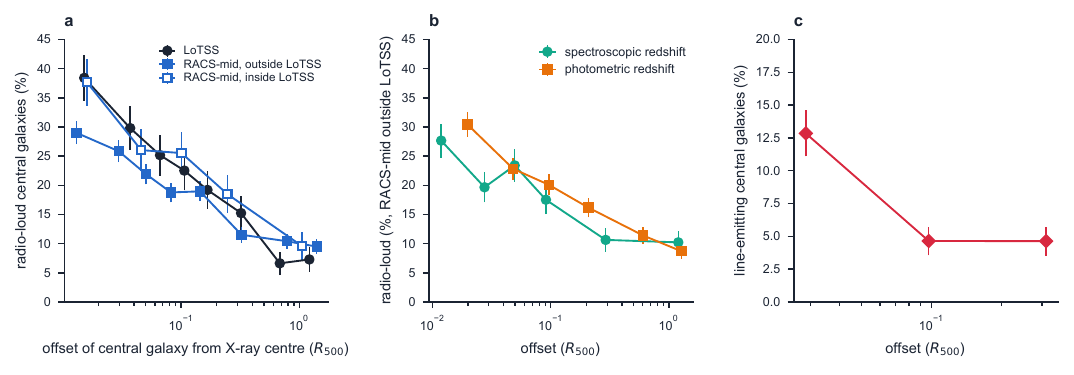}
\caption{\textbf{Radio activity and line emission against the offset of the central galaxy
from the X-ray centre.} \textbf{a}, Fraction of radio-loud ($P\ge3\times10^{23}\,\Lw$)
BCGs in bins of offset with equal numbers of clusters, in LoTSS (circles; eight bins),
RACS-mid outside the LoTSS sample (filled squares; eight bins) and inside it (open squares;
five bins). \textbf{b}, The same for RACS-mid outside LoTSS in six bins, split by the type
of redshift. \textbf{c}, Fraction of central galaxies (optical
centre) with H$\alpha$ or [O\,\textsc{ii}] emission in terciles of the offset between the
optical centre and the X-ray centre. Error bars are binomial.}
\label{fig:fraction}
\end{figure*}

\section{Results}\label{sec:results}
\subsection{The radio-loud fraction falls with the offset}\label{sec:main}
Figure~\ref{fig:fraction}a shows how the radio-loud fraction changes with offset in eight
bins with equal numbers of clusters. In LoTSS it falls from 34 per cent in the
quartile with the smallest offsets (median 0.027\,$R_{500}$) to 7 per
cent in the quartile with the largest (0.92\,$R_{500}$), a factor of five. In
RACS-mid outside LoTSS it falls from 27 to 10 per cent, a factor of
2.7. The RACS-mid clusters inside LoTSS follow the LoTSS curve. We can also compare the
offsets directly. The median offset of radio-loud central galaxies is
0.07\,$R_{500}$ in LoTSS and 0.06\,$R_{500}$ in RACS-mid, while radio-quiet
ones have 0.16 and 0.12, larger by factors of 2.3 and
2.1.

The logistic regression gives a coefficient of $-$0.75$\pm$0.08 for the log offset in LoTSS
(9.4\,$\sigma$), $-$0.46$\pm$0.05 in RACS-mid outside LoTSS (10.3\,$\sigma$)
and $-$0.67$\pm$0.11 in RACS-mid inside LoTSS (6.2\,$\sigma$). In LoTSS this means that
the odds of a radio-loud central galaxy drop by about half ($e^{-0.75}=0.47$) when the
offset increases by one standard deviation. With all quantities of Eq.~(\ref{eq:logit}) in
the model, the best fits are
\begin{align}
\ln\frac{p}{1-p}={}&-1.54+0.20\,x_\lambda+0.32\,x_z+0.09\,x_{\rm exp}\nonumber\\
&-0.08\,x_{\rm cts}-0.78\,x_{\rm off}\quad\mbox{(LoTSS)},\label{eq:fitL}\\
\ln\frac{p}{1-p}={}&-1.62+0.27\,x_\lambda+0.26\,x_z+0.02\,x_{\rm exp}\nonumber\\
&-0.04\,x_{\rm cts}-0.47\,x_{\rm off}\quad\mbox{(RACS-mid)},\label{eq:fitR}
\end{align}
with the errors in Table~\ref{tab:model}. The offset has by far the largest coefficient.
For a cluster with average properties (all $x=0$) these equations give a probability of 18
per cent in LoTSS and 17 per cent in RACS-mid. If only the offset is one standard deviation
smaller, the probability rises to 32 and 24 per cent, and if it is one standard deviation
larger, it falls to 9 and 11 per cent.

 Both surveys show the effect clearly and with
the same sign, but its strength differs by 2.9\,$\sigma$. Before the test we had asked for a difference below $2\sigma$, so this condition was not
met. In the confirmation
sample the effect is equally strong for clusters with spectroscopic ($-$0.44$\pm$0.08) and
photometric ($-$0.44$\pm$0.05) redshifts (Fig.~\ref{fig:fraction}b; here the model also
includes the concentration of Sect.~\ref{sec:robust}).

\subsection{The trend does not depend on our choices}\label{sec:robust}
\begin{figure}[!t]
\centering
\includegraphics[width=\columnwidth]{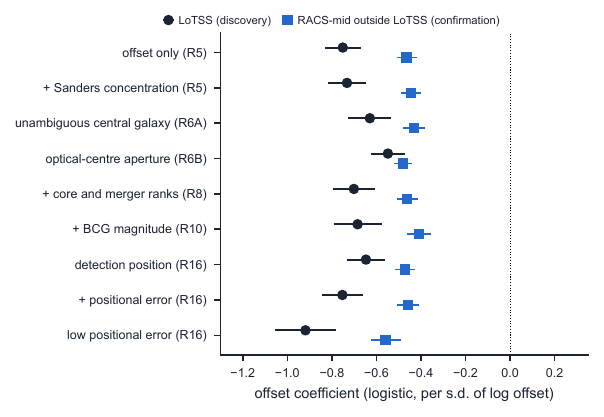}
\caption{\textbf{Robustness of the offset coefficient.} Logistic coefficient of the
standardised log offset on the radio-loud flag in the discovery (LoTSS, circles) and
confirmation (RACS-mid outside LoTSS, squares) samples under the controls of
Sect.~\ref{sec:robust}. The labels R5 to R16 refer to the list of tests in Appendix~\ref{app:ledger}.}
\label{fig:forest}
\end{figure}

We now check whether the trend could come from something other than the offset itself.
Figure~\ref{fig:forest} summarises the first of these checks. We defined all of them in
advance.

\textit{Concentration.} The concentration compares the X-ray brightness within $0.1R_{500}$
and within $R_{500}$, and a high value is the standard sign of a cool core. When we add
the log concentration of the eRASS1 morphology catalogue \citep{Sanders2025} to the model, the offset coefficient stays at $-$0.73$\pm$0.09 and $-$0.45$\pm$0.04. The
concentration itself adds little, with coefficients of 0.09$\pm$0.08
(1.0\,$\sigma$) and 0.14$\pm$0.05 (2.9\,$\sigma$).

\textit{The choice of the central galaxy.} In 76 per cent of the clusters the
BCG lies within $1''$ of the optical centre, so there is little doubt about which galaxy
is the central one. In these clusters the coefficient is $-$0.63$\pm$0.10 (6.5\,$\sigma$,
$n=909$) and $-$0.43$\pm$0.05 (8.8\,$\sigma$, $n=3270$), and in the others it is
$-$0.46$\pm$0.22 and $-$0.40$\pm$0.11. Picking the wrong galaxy therefore does not explain the trend.

\textit{A radio flag without a galaxy.} We can also avoid choosing a galaxy. We count any
source above the threshold within $0.1R_{500}$ of the optical centre and measure the
offset from the optical centre. The coefficients are then $-$0.55$\pm$0.08
(7.2\,$\sigma$) and $-$0.48$\pm$0.04 (11.8\,$\sigma$), and the two surveys agree
within the errors.

\textit{The luminosity of the BCG.} More luminous galaxies are more often radio-loud
\citep{Best2005}. When we add the absolute magnitude of the BCG, the offset coefficient is
$-$0.68$\pm$0.11 and $-$0.41$\pm$0.05 (6.4 and 7.7\,$\sigma$).

\textit{The X-ray centre.} If we use the detection position instead of the fit, the
coefficient is $-$0.65$\pm$0.08 and $-$0.47$\pm$0.05. If we add the positional error in units of
$R_{500}$ to the model, it is $-$0.75$\pm$0.09 and $-$0.46$\pm$0.05, and the error itself has
coefficients of $-$0.28$\pm$0.14 and $-$0.17$\pm$0.06. The trend is stronger in the half of
the clusters with the better positions, $-$0.92$\pm$0.14 and $-$0.56$\pm$0.07. Uncertain X-ray
centres thus weaken the trend and do not produce it.

\textit{The X-ray morphology.} With the core and merger ranks in the model, the offset
coefficient is $-$0.70$\pm$0.09 and $-$0.46$\pm$0.05. The core rank itself has 0.07$\pm$0.10 and
0.18$\pm$0.05.

\label{sec:defs}\textit{The definition of radio-loud.} We changed the power threshold, the
flux limit and the match radius one at a time (Table~\ref{tab:r17}). The redshift limit of
RACS-mid moves with the threshold, from $z=0.19$ to 0.52. The coefficient always lies
between $-$0.86 and $-$0.35, and it is always more than 6.5\,$\sigma$ from
zero in both samples. It is weakest for the highest threshold. In relative terms, however,
powerful sources change at least as much as weaker ones. From the smallest to the largest
tercile of offset, the LoTSS fraction falls from 32 to 9 per cent above
$3\times10^{23}\,\Lw$ and from 12 to 3.5 per cent above
$3\times10^{24}\,\Lw$.

\begin{table}[!t]
\caption{Offset coefficient (logistic, per standard deviation of log offset) for variants
of the radio-loud definition. $n_{\rm RL}$ is the number of radio-loud galaxies. The
fiducial model is that of Table~\ref{tab:model}; its errors differ slightly because the
bootstrap resamplings are independent. The small and large match radii are $4''$ and $10''$ (LoTSS)
or $6''$ and $12''$ (RACS-mid).}
\label{tab:r17}
\centering\footnotesize\setlength{\tabcolsep}{3pt}
\resizebox{\columnwidth}{!}{\begin{tabular}{lrrrr}
\toprule
 Variant & LoTSS coefficient & $n_{\rm RL}$ & RACS-mid coefficient & $n_{\rm RL}$ \\
\midrule
fiducial & $-$0.78$\pm$0.09 & 248 & $-$0.47$\pm$0.04 & 785 \\
threshold $10^{23}$ & $-$0.70$\pm$0.09 & 257 & $-$0.50$\pm$0.06 & 556 \\
threshold $10^{24}$ & $-$0.60$\pm$0.09 & 178 & $-$0.35$\pm$0.04 & 923 \\
flux limit 2 mJy & $-$0.75$\pm$0.10 & 216 & $-$0.45$\pm$0.05 & 485 \\
radius small & $-$0.86$\pm$0.11 & 196 & $-$0.49$\pm$0.05 & 710 \\
radius large & $-$0.71$\pm$0.08 & 319 & $-$0.44$\pm$0.04 & 890 \\
\bottomrule
\end{tabular}}
\end{table}

\label{sec:counts}\textit{Photon counts.} With few photons the X-ray centre is uncertain,
and the measured offsets become larger. From the lowest to the highest of five count bins,
the median offset falls from 0.19 to 0.032\,$R_{500}$ in LoTSS and from
0.28 to 0.053\,$R_{500}$ in RACS-mid, along with the positional error
(0.073 to 0.020 and 0.063 to 0.024\,$R_{500}$). If
noise produced the trend, it would disappear at high counts. Instead, the coefficient is
negative in all five bins of both samples, between $-$0.89 and $-$0.48 in LoTSS
and between $-$0.68 and $-$0.27 in RACS-mid. In the confirmation sample it is more
than $2\sigma$ below zero in every bin, including the one with the most photons
($-$0.56$\pm$0.09, 6.6\,$\sigma$).

\label{sec:kpc}\textit{Units.} The median offset is 109\,kpc in LoTSS and
78\,kpc in RACS-mid. The AIC differences between
the models with the offset in kpc and in units of $R_{500}$, kpc minus $R_{500}$, are +4.3 and +2.0. They slightly favour $R_{500}$, but not enough to
decide. This is not surprising, because $R_{500}$ varies by only a factor of about two.

\label{sec:mass}\textit{Cluster mass.} The radio-loud fraction depends on cluster mass in
some samples \citep{Best2005}, and the offset could simply follow mass. When we add
$M_{500}$ and $L_{500}$ to the model, the offset coefficients are $-$0.80$\pm$0.09
(9.2\,$\sigma$) and $-$0.47$\pm$0.05 (9.7\,$\sigma$), the same as before.
The effect does not change significantly with mass either: the interaction term is
$-$0.02$\pm$0.07 (0.3\,$\sigma$) in LoTSS and $-$0.10$\pm$0.04 (2.5\,$\sigma$)
in RACS-mid, and the offset coefficient is significant in each mass tercile.

\subsection{Does the radio source move the X-ray centre?}\label{sec:dose}
The trend could also arise the other way round. If the AGN in a radio-loud galaxy is bright in X-rays, it pulls the fitted X-ray centre towards the galaxy
and makes the offset look smaller. Radio power and X-ray luminosity increase
together at a given black-hole mass, a relation known as the fundamental plane of
black-hole activity \citep{Merloni2003}. We would then expect a stronger effect for more powerful radio
sources. The weakest ones should show little, because their X-ray cores are much fainter
than the cluster at the depth of eRASS1. To test this, we compare the offsets of
radio-loud and radio-quiet galaxies in three bins of radio power (Sect.~\ref{sec:power2}).

We find the opposite (Fig.~\ref{fig:dose}a). The weakest radio sources already have the
smallest offsets. Compared with radio-quiet galaxies, the offset in the first bin is lower
by $-$0.44$\pm$0.06 dex in LoTSS (7.4\,$\sigma$; a factor of 0.37; $n=80$) and
by $-$0.32$\pm$0.04 dex in RACS-mid (8.8\,$\sigma$; a factor of 0.48;
$n=289$). From the first to the third bin it changes by +0.15 dex
(1.7\,$\sigma$) and +0.04 dex (0.6\,$\sigma$). These changes are
consistent with zero, and they have the wrong sign for a pull on the X-ray centre. This
meets the criterion we had set, more than $3\sigma$ in the first bin of both samples and
no growth beyond $2\sigma$.

\label{sec:shape}\textit{Shape.} The radio power falls with offset as well. The Tobit
regression gives a slope of $-$0.64$\pm$0.06 per standard deviation in LoTSS
(10.1\,$\sigma$; $n=465$ detections) and $-$0.36$\pm$0.03 in RACS-mid
(11.6\,$\sigma$; $n=1330$). With the BCG magnitude in the model the slopes
are $-$0.53$\pm$0.06 and $-$0.30$\pm$0.03 (Fig.~\ref{fig:dose}b). We also looked for an
offset at which the radio-loud fraction suddenly drops (Sect.~\ref{sec:checks}). A break does not improve the fit in either sample ($\Delta{\rm AIC}=$\,$-$1.7 and
$-$0.0 in favour of the straight line), and the best-fit breaks, 0.15 and
0.03\,$R_{500}$, do not agree. The fraction falls smoothly from $0.02$ to about
$1\,R_{500}$.

\label{sec:evol}\textit{Evolution.} We see no change with redshift. The interaction
between offset and redshift is $-$0.13$\pm$0.08 in LoTSS (1.6\,$\sigma$) and $-$0.06$\pm$0.04 in
RACS-mid (1.3\,$\sigma$), and the offset coefficient lies between $-$4.2 and
$-$6.7\,$\sigma$ in each of three redshift bins of both samples
(Fig.~\ref{fig:dose}c). Offsets in units of $R_{500}$ are noisier at high redshift, so we
could have missed a small evolution. The offset may matter a little less in richer
clusters, with interactions of 0.19$\pm$0.08 (2.5\,$\sigma$) and 0.11$\pm$0.04
(2.6\,$\sigma$), but this does not reach the $3\sigma$ we asked for.

\subsection{Line emission from the central galaxy}\label{sec:lines}
Optical emission lines from the central galaxy are a classical sign of cooling gas
\citep{Cavagnolo2009,Hamer2016}. Of 859 BCGs with spectra at $0.05<z<0.35$, 38 show H$\alpha$ emission. For 25
of them we detect all four lines of the Baldwin--Phillips--Terlevich (BPT) diagram
\citep{Kauffmann2003,Kewley2001}. Of these, 19 lie in the region of AGN or low-ionisation
nuclear emission-line regions (LINERs), and none in the star-forming region. Galaxies in
clusters with a high core rank show lines more often. From the bottom to the top of the
ranking the log odds increase by 3.8$\pm$1.1
(3.6\,$\sigma$; area under the curve 0.77), and the share of emitters is
12 per cent in the top core-rank quartile and 1 per cent in the bottom
one. We repeated this test with new galaxies, using DESI [O\,\textsc{ii}] at $0.35\le
z<0.6$ ($n=237$, 20 emitters), and found 3.3\,$\sigma$
(0.76). Both lines together, at the optical centre ($n=1099$, 81
emitters), give 5.0\,$\sigma$ (0.74).

Line emission becomes rarer with offset too (Fig.~\ref{fig:fraction}c). The coefficient is
$-$0.71$\pm$0.16 (4.3\,$\sigma$; $n=1099$, 81 emitters). In the
tercile with the smallest offsets 12.8 per cent of the galaxies are emitters,
against 4.6 and 4.6 per cent in the other two. When we fit the offset and
the core rank together, both matter, with $-$0.45$\pm$0.15 (2.9\,$\sigma$)
for the offset and 0.72$\pm$0.19 (3.8\,$\sigma$) for the core rank. Between 40
and 48 per cent of the emitters are radio-loud, but only 22 to 23 per cent of the other
galaxies.

\subsection{Radio-loud sources elsewhere in the cluster}\label{sec:sat}
When the central galaxy is not radio-loud, are there other radio-loud galaxies in the
cluster? To find out, we counted the sources between $0.05$ and $1\,R_{500}$ and subtracted
the background (Sect.~\ref{sec:satmethod}). We did not predict the sign of the result. On average there are
0.86 extra sources per cluster in LoTSS and 0.35 in RACS-mid. Their number
grows with richness (9.1 and 6.8\,$\sigma$), as we expect for
radio galaxies that belong to the cluster.

Their number also grows with the offset between the optical centre and the X-ray centre, by
0.24$\pm$0.05 per standard deviation in LoTSS (5.4\,$\sigma$) and 0.16$\pm$0.02 in
RACS-mid (8.7\,$\sigma$). After this result we defined three further tests, and
asked for more than $3\sigma$ in both samples in each of them. All three passed, with at
least 5.0\,$\sigma$. The coefficients are 0.25$\pm$0.04 and 0.16$\pm$0.02 with
$M_{500}$ and $L_{500}$ in the model, 0.24$\pm$0.05 and 0.15$\pm$0.02 without the radio source
of the BCG, and 0.21$\pm$0.04 and 0.13$\pm$0.02 with an inner radius of $0.3R_{500}$. The
increase is not limited to clusters with photometric redshifts, where unrelated sources
are more likely. It is 0.23$\pm$0.05 (4.3\,$\sigma$) and 0.13$\pm$0.03
(3.9\,$\sigma$) in clusters with spectroscopic redshifts, and 0.23$\pm$0.10 and
0.16$\pm$0.02 in the others. It is strongest in the outskirts, where galaxies and groups
fall into the cluster. In annuli of $0.05$--$0.3$, $0.3$--$0.6$ and $0.6$--$1\,R_{500}$
the coefficients are 0.031$\pm$0.020, 0.104$\pm$0.027 and 0.103$\pm$0.033 in LoTSS and
0.019$\pm$0.007, 0.051$\pm$0.010 and 0.077$\pm$0.013 in RACS-mid (2.9,
5.3 and 5.7\,$\sigma$). Neighbouring clusters do not explain it.
Only 7 (LoTSS) and 20 (RACS-mid) per cent of the clusters have a
companion within $2R_{500}$ in the catalogue, and having one makes no difference
($-$0.055$\pm$0.058 and 0.017$\pm$0.026). The offset coefficient is 0.24$\pm$0.05 and
0.15$\pm$0.02 when we allow for companions, and 0.25$\pm$0.05 and 0.12$\pm$0.02 in clusters
without one.

From the smallest to the largest tercile of offset, the number of radio-loud central
galaxies per cluster falls from 0.31 to 0.11 in LoTSS (0.25
to 0.11 in RACS-mid), and the number of sources elsewhere rises from
0.74 to 0.89 (0.27 to 0.40). The sum hardly
changes, which made us wonder whether the total number is conserved. We had this idea only
after seeing the data, and a regression does not support it. The total rises slightly, by
0.14$\pm$0.04 per standard deviation in LoTSS (3.2\,$\sigma$) and 0.09$\pm$0.02
in RACS-mid (5.1\,$\sigma$), because the increase elsewhere (0.24$\pm$0.05
and 0.15$\pm$0.02) is larger than the decrease at the centre ($-$0.10$\pm$0.01 and
$-$0.05$\pm$0.01). For the clusters in both surveys the rise is 0.04$\pm$0.05 with the
RACS-mid counts and 0.13$\pm$0.06 with the LoTSS counts.

We do not know what these extra sources are. A displaced or sloshing atmosphere may feed
other galaxies, the merger may trigger radio galaxies, or we may see sources in groups
along the same line of sight. What we can say is that clusters with a displaced central
galaxy do not lack radio-loud galaxies. They only lack them at the centre.

\subsection{Other properties of the central galaxies}\label{sec:spix}
\textit{Spectral index.} For 182 central sources above 1\,mJy in both surveys we can
measure the spectral index between 144 and 1367.5\,MHz. The median is $\alpha=0.77$.
The spectra appear flatter at large offset. The index changes by $-$0.130$\pm$0.026 per standard
deviation (5.0\,$\sigma$, at fixed redshift and power), its median falls from
0.88 in the tercile with the smallest offsets to 0.68 in the largest, and the
fraction of sources with $\alpha>1.2$ falls from 20 to 3 per cent.
The selection could produce this, because faint LoTSS sources with steep spectra are
missing in RACS-mid, and faint sources have larger offsets. We therefore defined a second
round of tests, which gave a mixed answer. In
this round we compare sources at fixed redshift and LoTSS flux. When we use all
327 LoTSS sources and treat the 145 without a RACS-mid detection as lower limits, we find
$-$0.040$\pm$0.031 (1.3\,$\sigma$). When we use only bright sources
($S_{144}\ge30$\,mJy, of which RACS-mid detects 92 per cent; $n=113$),
we find $-$0.096$\pm$0.029 (3.3\,$\sigma$). We therefore do not claim that displaced
central sources have flatter spectra.

\label{sec:colour}\textit{Colour and size.} Central galaxies in cool-core clusters tend to
be bluer, so we expected redder colours at large offset. We tested this with DESI Legacy
Surveys DR10 magnitudes and effective radii of the BCGs at $0.05<z<0.35$ (771
clusters in LoTSS and 3908 in RACS-mid), at fixed absolute $r$ magnitude. Our
expectation was wrong. The offset coefficient is $-$0.015$\pm$0.006 for $g-r$ and $-$0.010$\pm$0.004 for
$r-z$ in LoTSS (2.6 and 2.7\,$\sigma$, below the $3\sigma$ we asked
for), and $-$0.010$\pm$0.002 and $-$0.010$\pm$0.002 in RACS-mid (5.1 and
5.0\,$\sigma$). Displaced galaxies are thus slightly bluer, by only about
0.01\,mag. In an exploratory test we also found that they are smaller at the same
magnitude, by $-$0.026$\pm$0.009 (3.0\,$\sigma$) and $-$0.041$\pm$0.004
(10.6\,$\sigma$) in $\log r_{\rm e}$. This would make sense if they lack the
extended envelope of a dominant central galaxy.

\label{sec:vdisp}\textit{Velocity dispersion.} A merger can raise the velocity dispersion
of a cluster at fixed mass. The optical catalogue gives dispersions for 1043 clusters
with at least five members (median 10, error about 30 per cent). We fitted the
log dispersion against $M_{500}$, redshift, richness, offset and both ranks. The dispersion rises with
richness (0.126$\pm$0.019, 6.7\,$\sigma$), as it should, but it does not depend on
the offset (0.009$\pm$0.007, 1.1\,$\sigma$). With such large errors, we could only have seen a strong effect.

\textit{Mid-infrared colour.} AGN that accrete fast (radiative-mode AGN) are bright in the
mid-infrared. If disturbed clusters fed such AGN, we would expect more of them at large
offset. However, only 1 of 5701
central galaxies with a $W1$ detection has $W1-W2\ge0.8$, the usual criterion \citep{Stern2012}, and the median
colour is 0.23, so we could not do this test. The colour itself does not change with
offset ($-0.001\pm0.001$ per standard deviation).

\subsection{Do simulations show the same trend?}\label{sec:simres}
We measure offsets and black-hole activity in the simulated clusters as described in
Sect.~\ref{sec:simmethod}. The simulated offsets are smaller than the
observed ones, with medians of $0.056$ to $0.064\,R_{500}$ and a scatter of $0.31$ to
$0.40$ dex, compared with 0.17 and 0.64 in the data. 

Two of the four simulations show the observed sign at more than $3\sigma$
(Fig.~\ref{fig:sims}). These are FLAMINGO jet, with $-$0.27$\pm$0.05 (5.3\,$\sigma$,
$n=2241$), and FLAMINGO with the strongest feedback, with $-$0.24$\pm$0.06
(4.0\,$\sigma$). The fiducial run gives $-$0.05$\pm$0.07 (0.6\,$\sigma$)
and Simba-C $-$0.76$\pm$0.28 (2.7\,$\sigma$, with only $n=273$
halos). We had asked for three out of four, so the simulations do not pass the test. Per
dex of offset, the two FLAMINGO variants give $-$0.89 and $-$0.67, close to
the data. The fiducial run ($-$0.15) is too weak and Simba-C ($-$1.93) too
strong. With the radio power from the fundamental plane the order changes
($-$0.51, $-$0.31, $-$0.57 and $-$2.17). The answer
thus depends on how we define activity, and we cannot say which simulation is better.

\section{Discussion}\label{sec:disc}
\subsection{What the offset tells us}
In a relaxed cluster with a cool core, the BCG sits at the X-ray peak. A large offset
means that a recent merger or sloshing has separated the gas from the galaxy, or that the
cluster has no dominant galaxy at its centre. In both cases the densest gas, which feeds
the black hole, is no longer where the galaxy is. Our result agrees with earlier work that
linked radio-loud central galaxies to cool cores and to a good alignment between the
galaxy and the X-ray peak
\citep{Best2005,Mittal2009,Cavagnolo2009,Hogan2015,Rossetti2017}. What we add is a
measurement of how strong the effect is. We also show that it appears at two frequencies,
with strengths that agree within a factor of 1.6, that it is smooth, and that the usual
artefacts do not explain it. A smooth trend is what we expect if the gas supply decreases
gradually with the displacement, although errors on the X-ray centre would also hide a
sharp threshold.

\subsection{Cause and effect}
A correlation does not tell us what causes what. The simplest explanation is that the
black hole starves when the gas moves away, because the cooling gas no longer reaches the
galaxy. It could also be the other way round, with jets that keep the gas settled and the
offset small. We have shown that the AGN does not shift the measured X-ray centre
(Sect.~\ref{sec:dose}), but we cannot exclude that the jets affect the motion of the gas. A
third possibility is that both depend on something else, for example on whether a massive,
dominant galaxy holds the gas in place and feeds the jets. The trend remains when we
account for the luminosity of the galaxy and for its identification, which speaks against
a simple version of this idea but does not rule it out.

We also cannot conclude that mergers switch off the radio activity. A core can slosh in a
cluster that is otherwise undisturbed, and the offset is larger when there is no dominant
galaxy. The emission
lines do suggest that the gas is the link. They become rarer with offset by a factor of
2.8 between the smallest tercile and the others, similar to the radio-loud fraction, and
galaxies with lines are twice as often radio-loud as those without. This is what we expect
if the same cold gas produces the lines and feeds the jets. With only 81
emitters, we give this result less weight than the radio one.

\subsection{Limitations and next steps}
The simulations show that black-hole activity can depend on the position of the X-ray peak
in codes with different feedback models, so this trend alone cannot tell us which model is
right. Our comparison is also only qualitative. We measured the simulated offsets with 100
photons and from the halo centre, and we defined activity differently from the radio data.
The fiducial run has the least complete black-hole match among the FLAMINGO runs, and
Simba-C has few halos. A better comparison needs simulated radio sources and simulated
survey X-ray centres.

There are two limitations in the data. A typical offset of $0.1$ to $0.2\,R_{500}$ is only
a few times larger than the median positional error, so we cannot tell an offset of a few
tens of kpc from none. And we chose the offset after working with the morphology ranks. We
expected the offset to matter from the literature, so this has little influence on its
significance.

DESI Data Release 2 will add spectra to the 859 BCGs we used here, the next eROSITA
releases will give better X-ray positions, and deeper radio surveys will reach weaker
sources. For clusters with Chandra or XMM-Newton data in the archives, we can already test
whether the trend becomes stronger with a more accurate X-ray centre.

\section{Conclusions}\label{sec:conc}
We studied how the radio activity of central galaxies depends on their offset from the
X-ray centre in eRASS1 clusters. We used LoTSS as the discovery sample and RACS-mid,
mostly in a different part of the sky, as the confirmation sample, and set the criteria of
our tests in advance. We find that:
\begin{enumerate}
\item From the quartile with the smallest offsets to that with the largest, the radio-loud
fraction falls from 34 to 7 per cent in LoTSS and from 27 to
10 per cent in RACS-mid. The logistic coefficients are $-$0.75$\pm$0.08 and $-$0.46$\pm$0.05
per standard deviation of log offset (9.4 and 10.3\,$\sigma$).
\item The fraction falls smoothly. Cluster mass, redshift, the definition of radio-loud
and the choice of the galaxy or the X-ray centre do not explain the trend, and neither
does a pull of the radio source on the X-ray centre.
\item Line emission from the central galaxy also becomes rarer with offset. Radio-loud
sources elsewhere in the cluster become more common, so the total number per cluster does
not fall.
\item Two of four simulations show the observed sign, but the comparison depends on how
activity is defined.
\end{enumerate}

\begin{acknowledgements}
I acknowledge support from the Jane and Aatos Erkko Foundation (PlasmaAI project), the
Finnish Ministry of Education and Culture (Global Programme), and the Research Council of
Finland EuroHPC MomEnt project (number 373416). I thank K. Dolag, as PI of the
Magneticum simulations, and V. Biffi for the public Magneticum light-cone and PHOX photon
data, the FLAMINGO collaboration for the public release of the simulation data and
lightcone maps, and the eROSITA-DE consortium for the eRASS1 data release (DR1). This work
used the CANDIDE computer system at the IAP supported by grants from the PNCG, CNES and
the DIM-ACAV and maintained by S.~Rouberol. I also
acknowledge CSC -- IT Center for Science, Finland, for computational resources. This work used public data from
LoTSS, RACS, DESI Data Release 1, SDSS, AllWISE and the Legacy Surveys DR10; Chandra data
from the Chandra Data Archive and XMM-Newton EPIC-pn mosaics (5XMM-DR15) distributed as
Hierarchical Progressive Surveys by the CDS; and the NOIRLab Astro Data Lab, the VizieR
catalogue service and the hips2fits service of the CDS. This work made use of
Python 3.11 \citep{VanRossum2009}, NumPy \citep{Harris2020}, SciPy \citep{Virtanen2020},
pandas \citep{McKinney2010}, Astropy \citep{Astropy2013,Astropy2018,Astropy2022} and
Matplotlib \citep{Hunter2007}.
\end{acknowledgements}

\section*{Data availability}
All data used are public: the eRASS1 cluster catalogues (eROSITA-DE DR1); the LoTSS-DR3
and RACS-mid catalogues and the radio-halo compilation of \citet{Botteon2022} through
VizieR; DESI DR1, SDSS, AllWISE and Legacy Surveys DR10 through the NOIRLab Astro Data
Lab; Chandra and XMM-Newton through their archives. The merger and core ranks are on Zenodo,
DOI \href{https://doi.org/10.5281/zenodo.23286768}{10.5281/zenodo.23286768}.

\bibliographystyle{aa}
\bibliography{references}

\begin{thebibliography}{42}
\expandafter\ifx\csname natexlab\endcsname\relax\def\natexlab#1{#1}\fi

\bibitem[{{Abdurro'uf} {et~al.}(2022)}]{Abdurrouf2022}
{Abdurro'uf} {et~al.} 2022, The Astrophysical Journal Supplement Series
  [\eprint{2112.02026}]

\bibitem[{{Astropy Collaboration}(2013)}]{Astropy2013}
{Astropy Collaboration}. 2013, Astronomy \& Astrophysics, 558, A33

\bibitem[{{Astropy Collaboration}(2018)}]{Astropy2018}
{Astropy Collaboration}. 2018, The Astronomical Journal, 156, 123

\bibitem[{{Astropy Collaboration}(2022)}]{Astropy2022}
{Astropy Collaboration}. 2022, The Astrophysical Journal, 935, 167

\bibitem[{Best {et~al.}(2005{\natexlab{a}})Best, Kauffmann, Heckman,
  Brinchmann, Charlot, Ivezi{\'c}, \& White}]{Best2005}
Best, P.~N., Kauffmann, G., Heckman, T.~M., {et~al.} 2005{\natexlab{a}},
  Monthly Notices of the Royal Astronomical Society, 362, 25

\bibitem[{Best {et~al.}(2005{\natexlab{b}})Best, Kauffmann, Heckman, \&
  Ivezi{\'c}}]{Best2005Sample}
Best, P.~N., Kauffmann, G., Heckman, T.~M., \& Ivezi{\'c}, {\v Z}.
  2005{\natexlab{b}}, Monthly Notices of the Royal Astronomical Society, 362, 9

\bibitem[{Botteon {et~al.}(2022)}]{Botteon2022}
Botteon, A. {et~al.} 2022, Astronomy \& Astrophysics, 660, A78

\bibitem[{Brinchmann {et~al.}(2004)Brinchmann, Charlot, White,
  {et~al.}}]{Brinchmann2004}
Brinchmann, J., Charlot, S., White, S. D.~M., {et~al.} 2004, Monthly Notices of
  the Royal Astronomical Society, 351, 1151

\bibitem[{Bulbul {et~al.}(2024)Bulbul, Liu, Kluge, Zhang, Sanders, Bahar,
  {et~al.}}]{Bulbul2024}
Bulbul, E., Liu, A., Kluge, M., {et~al.} 2024, Astronomy \& Astrophysics, 685,
  A106

\bibitem[{Cavagnolo {et~al.}(2009)Cavagnolo, Donahue, Voit, \&
  Sun}]{Cavagnolo2009}
Cavagnolo, K.~W., Donahue, M., Voit, G.~M., \& Sun, M. 2009, The Astrophysical
  Journal Supplement Series, 182, 12

\bibitem[{Dav{\'e} {et~al.}(2019)Dav{\'e}, Angl{\'e}s-Alcázar, Narayanan, Li,
  Rafieferantsoa, \& Appleby}]{Dave2019}
Dav{\'e}, R., Angl{\'e}s-Alcázar, D., Narayanan, D., {et~al.} 2019, Monthly
  Notices of the Royal Astronomical Society, 486, 2827

\bibitem[{{DESI Collaboration}(2025)}]{DESIDR1}
{DESI Collaboration}. 2025, Data Release 1 of the Dark Energy Spectroscopic
  Instrument

\bibitem[{Fabian(1994)}]{Fabian1994}
Fabian, A.~C. 1994, Annual Review of Astronomy and Astrophysics, 32, 277

\bibitem[{Gozaliasl(2026)}]{Gozaliasl2026Paper1}
Gozaliasl, G. 2026, The Multiband Cluster Atlas. {I}. Merger and cool-core
  ranks of {eRASS1} galaxy clusters from photon-matched simulations, A\&A,
  submitted

\bibitem[{Hamer {et~al.}(2016)Hamer, Edge, Swinbank, Wilman, Combes,
  Salom{\'e}, Fabian, Crawford, Russell, Hlavacek-Larrondo, McNamara, \&
  Bremer}]{Hamer2016}
Hamer, S.~L., Edge, A.~C., Swinbank, A.~M., {et~al.} 2016, Monthly Notices of
  the Royal Astronomical Society [\eprint{1603.03047}]

\bibitem[{Harris {et~al.}(2020)Harris, Millman, van~der Walt,
  {et~al.}}]{Harris2020}
Harris, C.~R., Millman, K.~J., van~der Walt, S.~J., {et~al.} 2020, Nature, 585,
  357

\bibitem[{Hogan {et~al.}(2015)Hogan, Edge, Hlavacek-Larrondo,
  {et~al.}}]{Hogan2015}
Hogan, M.~T., Edge, A.~C., Hlavacek-Larrondo, J., {et~al.} 2015, Monthly
  Notices of the Royal Astronomical Society [\eprint{1507.03019}]

\bibitem[{Hough {et~al.}(2024)Hough, Shao, Cui, Loubser, Babul, Dav{\'e},
  Rennehan, \& Kobayashi}]{Hough2024}
Hough, R.~T., Shao, Z., Cui, W., {et~al.} 2024, Monthly Notices of the Royal
  Astronomical Society, arXiv:2406.04761

\bibitem[{Hudson {et~al.}(2010)Hudson, Mittal, Reiprich, Nulsen, Andernach, \&
  Sarazin}]{Hudson2010}
Hudson, D.~S., Mittal, R., Reiprich, T.~H., {et~al.} 2010, Astronomy and
  Astrophysics, 513, A37

\bibitem[{Hunter(2007)}]{Hunter2007}
Hunter, J.~D. 2007, Computing in Science \& Engineering, 9, 90

\bibitem[{Kauffmann {et~al.}(2003)Kauffmann, Heckman, Tremonti,
  {et~al.}}]{Kauffmann2003}
Kauffmann, G., Heckman, T.~M., Tremonti, C., {et~al.} 2003, Monthly Notices of
  the Royal Astronomical Society, 346, 1055

\bibitem[{Kewley {et~al.}(2001)Kewley, Dopita, Sutherland, Heisler, \&
  Trevena}]{Kewley2001}
Kewley, L.~J., Dopita, M.~A., Sutherland, R.~S., Heisler, C.~A., \& Trevena, J.
  2001, The Astrophysical Journal, 556, 121

\bibitem[{Kluge {et~al.}(2024)Kluge, Comparat, Liu, Balzer, Bulbul,
  Ider~Chitham, {et~al.}}]{Kluge2024}
Kluge, M., Comparat, J., Liu, A., {et~al.} 2024, Astronomy \& Astrophysics,
  688, A210

\bibitem[{Kugel {et~al.}(2023)Kugel, Schaye, Schaller, Helly, Braspenning,
  Elbers, {et~al.}}]{Kugel2023}
Kugel, R., Schaye, J., Schaller, M., {et~al.} 2023, Monthly Notices of the
  Royal Astronomical Society, 526, 6103

\bibitem[{{LOFAR Surveys}(2026)}]{SrcLoTSS}
{LOFAR Surveys}. 2026, LoTSS DR3: public data release,
  \url{https://www.lofar-surveys.org/dr3.html}, shimwell et al.,
  arXiv:2602.15949; accessed 13 October 2026; release date not stated on the
  page read

\bibitem[{Mann \& Ebeling(2012)}]{Mann2012}
Mann, A.~W. \& Ebeling, H. 2012, Monthly Notices of the Royal Astronomical
  Society, 420, 2120

\bibitem[{McConnell {et~al.}(2020)McConnell, Hale, Lenc, Banfield,
  {et~al.}}]{McConnell2020RACS}
McConnell, D., Hale, C.~L., Lenc, E., Banfield, J.~K., {et~al.} 2020,
  Publications of the Astronomical Society of Australia, 37, e048

\bibitem[{McKinney(2010)}]{McKinney2010}
McKinney, W. 2010, in Proceedings of the 9th Python in Science Conference,
  56--61

\bibitem[{McNamara \& Nulsen(2007)}]{McNamaraNulsen2007}
McNamara, B.~R. \& Nulsen, P. E.~J. 2007, Annual Review of Astronomy and
  Astrophysics, 45, 117

\bibitem[{Merloni {et~al.}(2003)Merloni, Heinz, \& Di~Matteo}]{Merloni2003}
Merloni, A., Heinz, S., \& Di~Matteo, T. 2003, Monthly Notices of the Royal
  Astronomical Society, 345, 1057

\bibitem[{Merloni {et~al.}(2024)Merloni, Lamer, Liu, {et~al.}}]{Merloni2024}
Merloni, A., Lamer, G., Liu, T., {et~al.} 2024, Astronomy \& Astrophysics, 682,
  A34

\bibitem[{Mittal {et~al.}(2009)Mittal, Hudson, Reiprich, \&
  Clarke}]{Mittal2009}
Mittal, R., Hudson, D.~S., Reiprich, T.~H., \& Clarke, T. 2009, Astronomy \&
  Astrophysics, 501, 835

\bibitem[{Peterson \& Fabian(2006)}]{PetersonFabian2006}
Peterson, J. \& Fabian, A. 2006, Physics Reports, 427, 1

\bibitem[{{Planck Collaboration} {et~al.}(2020){Planck Collaboration}, Aghanim,
  Akrami, {et~al.}}]{Planck2020}
{Planck Collaboration}, Aghanim, N., Akrami, Y., {et~al.} 2020, Astronomy \&
  Astrophysics, 641, A6

\bibitem[{Predehl {et~al.}(2021)Predehl, Andritschke, Arefiev, Babyshkin,
  Batanov, Becker, {et~al.}}]{Predehl2021}
Predehl, P., Andritschke, R., Arefiev, V., {et~al.} 2021, Astronomy \&
  Astrophysics, 647, A1

\bibitem[{Rossetti {et~al.}(2017)Rossetti, Gastaldello, Eckert, Della~Torre,
  Pantiri, Cazzoletti, {et~al.}}]{Rossetti2017}
Rossetti, M., Gastaldello, F., Eckert, D., {et~al.} 2017, Monthly Notices of
  the Royal Astronomical Society, 468, 1917

\bibitem[{Sanders {et~al.}(2025)Sanders, Bahar, Bulbul, Ghirardini, Liu, Clerc,
  {et~al.}}]{Sanders2025}
Sanders, J.~S., Bahar, Y.~E., Bulbul, E., {et~al.} 2025, Astronomy \&
  Astrophysics, 695, A160

\bibitem[{Schaye {et~al.}(2023)Schaye, Kugel, Schaller, Helly, Braspenning,
  Elbers, {et~al.}}]{Schaye2023}
Schaye, J., Kugel, R., Schaller, M., {et~al.} 2023, Monthly Notices of the
  Royal Astronomical Society, 526, 4978

\bibitem[{Shimwell {et~al.}(2022)Shimwell, Hardcastle, Tasse,
  {et~al.}}]{Shimwell2022}
Shimwell, T.~W., Hardcastle, M.~J., Tasse, C., {et~al.} 2022, Astronomy \&
  Astrophysics [\eprint{2202.11733}]

\bibitem[{Stern {et~al.}(2012)Stern, Assef, Benford, {et~al.}}]{Stern2012}
Stern, D., Assef, R.~J., Benford, D.~J., {et~al.} 2012, The Astrophysical
  Journal, 753, 30

\bibitem[{Van~Rossum \& Drake(2009)}]{VanRossum2009}
Van~Rossum, G. \& Drake, F.~L. 2009, Python 3 Reference Manual (Scotts Valley,
  CA: CreateSpace)

\bibitem[{Virtanen {et~al.}(2020)Virtanen, Gommers, Oliphant,
  {et~al.}}]{Virtanen2020}
Virtanen, P., Gommers, R., Oliphant, T.~E., {et~al.} 2020, Nature Methods, 17,
  261

\end{thebibliography}

\appendix
\twocolumn[{\centering\renewcommand{\thefigure}{A.1}\renewcommand{\theHfigure}{A.1.dose}%
\includegraphics[width=0.9\textwidth]{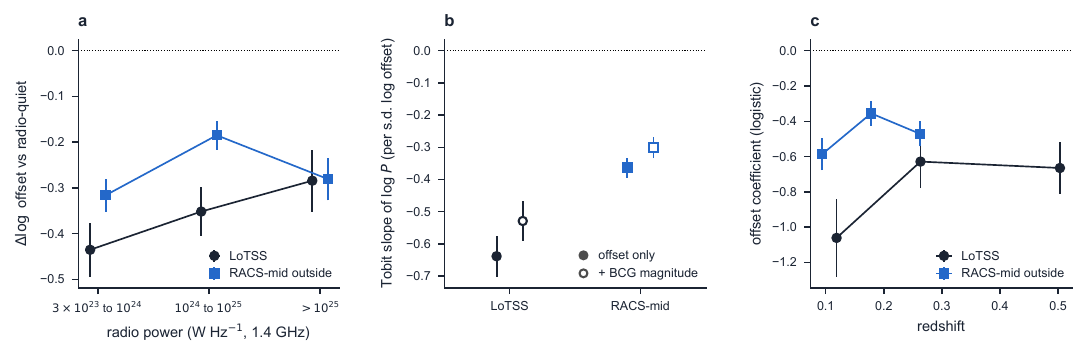}
\captionof{figure}{\textbf{Dose--response and evolution.} \textbf{a}, Difference in log offset
between radio-loud central galaxies in three bins of radio power and radio-quiet ones.
\textbf{b}, Slope of the Tobit regression of log radio power on the standardised log
offset (filled: offset only; open: with the absolute magnitude of the BCG). \textbf{c},
Logistic offset coefficient in three bins of redshift of each sample. All error bars are
bootstrap errors.}
\label{fig:dose}\vspace{12pt}}]
\section{Additional table and figures}\label{app:figs}
\setcounter{figure}{1}\label{app:model}Table~\ref{tab:model} gives the baseline model of Sect.~\ref{sec:stats}.
Richer clusters and, at fixed power threshold, clusters at higher redshift have higher
radio-loud fractions at fixed offset; exposure and counts are not significant once the
offset is in the model. Figures~\ref{fig:dose} and \ref{fig:sims} support
Sects.~\ref{sec:dose} and \ref{sec:simres}.

\begin{table}[H]
\caption{Baseline logistic model of the radio-loud flag (all covariates standardised).}
\label{tab:model}
\centering\footnotesize\setlength{\tabcolsep}{3pt}
\resizebox{\columnwidth}{!}{\begin{tabular}{lrrr}
\toprule
 Coefficient (per s.d.) & LoTSS & RACS-mid outside & RACS-mid inside \\
\midrule
intercept & $-$1.54$\pm$0.09 & $-$1.62$\pm$0.04 & $-$1.37$\pm$0.10 \\
log richness & 0.20$\pm$0.09 & 0.27$\pm$0.07 & 0.22$\pm$0.13 \\
redshift & 0.32$\pm$0.09 & 0.26$\pm$0.06 & 0.51$\pm$0.11 \\
log exposure & 0.09$\pm$0.08 & 0.02$\pm$0.06 & 0.02$\pm$0.10 \\
log counts & $-$0.08$\pm$0.10 & $-$0.04$\pm$0.06 & 0.06$\pm$0.13 \\
log offset & $-$0.78$\pm$0.09 & $-$0.47$\pm$0.05 & $-$0.65$\pm$0.11 \\
\midrule
$n$ (clusters) & 1208 & 4304 & 729 \\
\bottomrule
\end{tabular}}
\end{table}

\begin{figure}[H]
\centering
\includegraphics[width=\columnwidth]{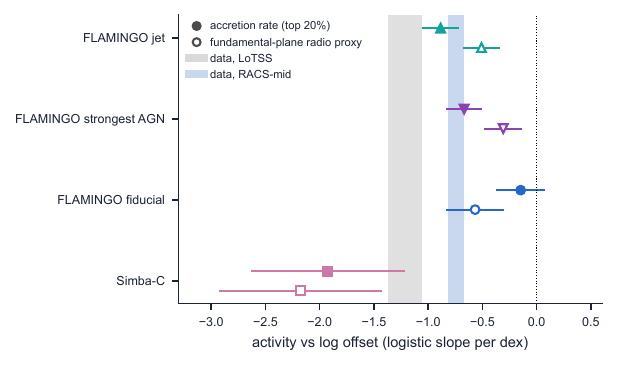}
\caption{\textbf{Simulated dependence of black-hole activity on the X-ray offset.}
Logistic slope per dex of the simulated offset for the top 20 per cent of accretion rate
(filled) and for a fundamental-plane radio proxy (open), for FLAMINGO jet, strongest
feedback (labelled strongest AGN), fiducial and Simba-C. The bands are the slopes of the
data per dex (LoTSS, grey; RACS-mid, blue).}
\label{fig:sims}
\end{figure}

\section{Emission-line samples}\label{app:lines}
The signal-to-noise ratio of a line comes from the flux and the error of the catalogue
(inverse variance for DESI). For DESI [O\,\textsc{ii}] the flux and the equivalent width
are the sums of the 3726 and 3729 components and the error the quadrature sum of their
errors. SDSS equivalent widths are negative in emission in the MPA-JHU tables and are
sign-reversed. The BPT classification requires [N\,\textsc{ii}]$\lambda$6584, H$\alpha$,
H$\beta$ and [O\,\textsc{iii}]$\lambda$5007, each with a signal-to-noise ratio above
three: star-forming below the line of \citet{Kauffmann2003}, composite between it and the
line of \citet{Kewley2001}, and AGN or LINER above.

\section{List of all tests}\label{app:ledger}
Table~\ref{tab:ledger} lists all our tests. Each round (R0, R1, and so on) deals with one
question, and the third column gives the number of tests in it. We set the limit for
success before we ran each round. There is no round R14.

\begin{table*}[!t]
\caption{List of all tests (24 October 2026). ``Supported'' means that the test passed the
limit we had set before running it, and ``not supported'' that it did not.}
\label{tab:ledger}
\centering\small
\resizebox{\textwidth}{!}{\begin{tabular}{llcl}
\toprule
Round & Question & Tests & Outcome \\
\midrule
R0 & DESI test of the redshift-type hypothesis (sample of 59 clusters) & 1 & inconclusive
(underpowered) \\
R0 & Core rank and H$\alpha$ emission of the brightest member & 1 & supported
(3.6\,$\sigma$) \\
R0 & Merger rank and velocity offset of the central galaxy & 1 & not supported
($-$0.03$\pm$0.12) \\
R1 & Radio flag in an aperture of the optical centre; discovery and confirmation & 2 & not
supported \\
R1 & Photometric clusters regain the signal with the aperture & 1 & not supported
($-$0.020$\pm$0.011) \\
R2 & [O\,\textsc{ii}] emission, new galaxies at $0.35<z<0.6$, core rank & 1 & supported
(3.3\,$\sigma$) \\
R2 & Line emission in the union at the optical centre, core rank & 1 & supported
(5.0\,$\sigma$) \\
R2 & Line emission and merger rank at fixed core rank & 1 & not supported ($-$0.45$\pm$0.54) \\
R3 & Sky-patch fixed effects remove the regional difference & 2 & not supported \\
R4 & Exposure-neutral ranks remove the regional difference & 2 & not supported \\
R5 & Offset and concentration against the radio-loud flag & 2 & offset significant in both
($\ge$9.4\,$\sigma$), homogeneity rule not met (2.9\,$\sigma$) \\
R6 & Offset with an unambiguous central galaxy (A) and with a galaxy-free flag (B) & 2 &
both supported \\
R7 & Offset dose--response with radio power (AGN pulling the X-ray centre) & 2 & not an
artefact \\
R8 & Network ranks beyond the offset & 2 & independent information (marginal) \\
R9 & Offset $\times$ redshift and offset $\times$ richness interactions & 2 & not
supported \\
R10 & Offset at fixed BCG magnitude; Tobit radio power; break in the dependence & 3 &
first two supported; no break \\
R11 & Line emission against offset & 1 & supported (4.3\,$\sigma$) \\
R12 & Simulated offset against black-hole activity, four simulations & 2 & sign not
reproduced by the rule (2 of 4) \\
R13 & Mid-infrared AGN against offset and ranks & 3 & inconclusive (1 AGN) \\
R15 & Radio halos and relics against the ranks & 2 & inconclusive (22 usable
clusters) \\
R16 & Offset from the detection position, positional error, low-error half & 3 & all
supported \\
R17 & Sensitivity to threshold, flux limit and match radius (7 variants) & 1 & robust (all
$>$6.5\,$\sigma$) \\
R18 & Offset with $M_{500}$ and $L_{500}$; offset $\times$ mass interaction & 2 & first
supported; no mass dependence \\
R19 & Offset against merger and core ranks & 2 & both supported \\
R20 & Offset effect within five count bins & 1 & supported \\
R21 & Radio-loud sources in the cluster volume against the offset & 2 & supported
(5.4 and 8.7\,$\sigma$) \\
R22 & Satellite excess with mass and luminosity, without the BCG source, inner radius 0.3
$R_{500}$ & 3 & all supported \\
R24 & Satellite excess in spectroscopic clusters; in three radial annuli & 2 & both
supported (excess strongest beyond $0.3R_{500}$) \\
R26 & Spectral index of central sources against the offset (both-detected) & 1 & supported
(5.0\,$\sigma$), selection-sensitive \\
R27 & The same, censored (a) and flux-complete (b) & 2 & (a) not supported, (b) supported
\\
R28 & Member velocity dispersion against offset and merger rank & 2 & not supported \\
R25 & Central-galaxy colours ($g-r$, $r-z$) against the offset & 2 & not supported (bluer,
tiny) \\
R29 & Offset in kpc or in $R_{500}$ units & 1 & not distinguished \\
R30 & Satellite excess with a companion-cluster indicator & 2 & supported (not driven by
neighbours) \\
R23 & Total (central plus satellite) count against the offset (post hoc) & -- & rises
mildly; not conserved \\
\bottomrule
\end{tabular}}
\end{table*}

\section{Radio activity and the X-ray morphology ranks}\label{app:ranks}
The merger and core ranks (Sect.~\ref{sec:atlas}) describe the state of a cluster from its
X-ray image alone, without the position of the central galaxy. Here we ask whether they
show the same link with radio activity as the offset. The answer is yes for the general
state of the cluster, but we cannot tell whether mergers have an effect of their own. The
results on the offset do not depend on this appendix.

\textit{How we measure it.} We compare the mean rank of clusters with a radio-loud and a
radio-quiet central galaxy, at fixed log richness and redshift, with a linear regression.
We call the difference a shift. A negative shift of the merger rank means that radio-loud
galaxies prefer clusters that look less like mergers. We also use a combined score,
$(\mbox{merger rank}-\mbox{core rank}+1)/2$, which is high for disturbed clusters without a
cool core.

\textit{What agrees in both surveys.} Radio-loud galaxies prefer relaxed clusters. The shift
of the combined score is $-$0.098$\pm$0.018 in LoTSS (see also Gozaliasl, in prep.) and
$-$0.046$\pm$0.010 in RACS-mid outside LoTSS. This agrees with the offset, as expected, because
clusters with a high merger rank also have larger offsets and clusters with a high core
rank smaller ones (Fig.~6 of \citetalias{Gozaliasl2026Paper1}). If we compare
clusters at the same offset, the shift becomes about half as large, $-$0.055$\pm$0.017
(3.2\,$\sigma$) and $-$0.021$\pm$0.009 (2.2\,$\sigma$). The ranks and the
offset thus share part of their information, but the ranks add a little of their own. This
just meets the limit we had set (below $-0.03$ at more than $3\sigma$ in LoTSS and below
$-0.02$ at more than $2\sigma$ in RACS-mid).

\textit{What differs between sky regions.} We can also ask which of the two ranks carries
the signal, by comparing clusters with the same value of the other rank. In the LoTSS
region it is the merger rank. Its shift at fixed core rank is $-$0.069$\pm$0.018 with LoTSS data
and $-$0.126$\pm$0.021 with RACS-mid data, while the shift of the core rank at fixed merger rank
is only 0.004$\pm$0.026. In the rest of the sky it is the core rank, with a shift of
0.053$\pm$0.010, while that of the merger rank is $-$0.000$\pm$0.011. RACS-mid gives both answers,
one in each region, so the reason must lie in the clusters or their X-ray data and not in
the radio data. With the offset in a logistic model, the merger rank also has opposite
signs in the two surveys, $-$0.24$\pm$0.10 and 0.09$\pm$0.05 per standard deviation.

This does not mean that the ranks are wrong. It means that we cannot separate two effects,
the merger itself and the lack of a cool core. We therefore do not claim that mergers
lower the radio activity.

\textit{Possible reasons.} We tested four explanations for the difference between the
regions, and none of them removes it.
(i) \textit{Wrong central galaxies.} With a radio flag within $0.1R_{500}$ of the optical
centre, which needs no galaxy, the shifts of the merger rank are $-$0.067$\pm$0.016 and
$-$0.011$\pm$0.009, the same as before. In the clusters with photometric redshifts, where errors
are more likely, the combined score gives $-$0.020$\pm$0.011 with this flag and $-$0.027$\pm$0.012 with
the BCG.
(ii) \textit{Local differences on the sky.} With a separate level for each patch of about
ten degrees, the shifts are $-$0.071$\pm$0.020 and $-$0.007$\pm$0.013, and still differ by
2.6\,$\sigma$.
(iii) \textit{Exposure time.} At fixed counts, redshift and richness, the ranks change with
declination, by $-$0.055$\pm$0.003 per 30 degrees for the merger rank and +0.034$\pm$0.003 for
the core rank. This comes from the exposure, with coefficients per dex of +0.296$\pm$0.011 for
the merger rank, $-$0.137$\pm$0.014 for the core rank and +0.36$\pm$0.02 for the log offset, because
at the same number of photons a longer exposure means a fainter cluster. When we recompute
the ranks in bins of counts and exposure, the shifts are $-$0.069$\pm$0.018 in LoTSS, 0.001$\pm$0.011
in RACS-mid outside LoTSS and $-$0.112$\pm$0.020 inside it, still 3.4\,$\sigma$ apart.
(iv) \textit{The offset.} At the same offset and core rank, the shifts of the merger rank
are smaller but still differ, $-$0.042$\pm$0.018, 0.021$\pm$0.010 and $-$0.103$\pm$0.022 in the same order.

\textit{Other tests of the merger rank.} At fixed core rank, the merger rank does not
predict line emission (a change of $-$0.45$\pm$0.54 in the log odds from the bottom to the top of
the ranking). It does not predict how fast the central galaxy moves relative to the cluster
(274 clusters with at least ten DESI members within $R_{500}$; coefficient
$-$0.03$\pm$0.12), and it is not related to the velocity dispersion (0.011$\pm$0.011,
1.0\,$\sigma$; Sect.~\ref{sec:vdisp}). In an exploratory split at the median merger
rank, the median speed in units of the velocity dispersion changes from 0.28 to 0.33, a
difference of $0.05\pm0.06$ (Mann--Whitney $p=0.99$). The velocities have large errors and
the line emitters are few, so we would only have seen a strong effect.

\end{document}